\documentclass[a4paper,11pt]{article}
\usepackage[utf8]{inputenc}
\usepackage{jheppub}
\usepackage{tikz}
\usepackage[miktex]{gnuplottex}
\usetikzlibrary{shapes,arrows,positioning,automata,backgrounds,calc,er,patterns}
\usepackage{tikz}
\usepackage{tikz-feynman}
\tikzfeynmanset{compat=1.0.0}
\usepackage{soul}
\usepackage{slashed} 
\usepackage{enumerate}
\usepackage{epsfig} 
\usepackage{float} 
\usepackage{subcaption} 
\usepackage{amsmath} 
\usepackage{wasysym} 
\usepackage{mathrsfs} 
\usepackage{amsfonts} 
\usepackage{amsbsy} 
\usepackage{amscd}    
\usepackage{multirow} 
\usepackage{tikz}
\usepackage{slashed}
\usepackage[miktex]{gnuplottex}
\usetikzlibrary{arrows,positioning,shapes.geometric} 
\usepackage{color}
\usepackage{verbatim}
\usepackage{xcolor}
\usepackage{aligned-overset}
\usepackage[bottom]{footmisc}

\makeatletter

\def\eeq{\end{equation}}
\def\beq{\begin{equation}}

\newcommand{\Rmnum}[1]{\expandafter\@slowromancap\romannumeral #1@}

\newcommand{\bea} {\begin{eqnarray}}
\newcommand{\eea} {\end{eqnarray}}

\newcommand{\gsim}{\raisebox{-0.13cm}{~\shortstack{$>$ \\[-0.07cm]
      $\sim$}}~}
\newcommand{\lsim}{\raisebox{-0.13cm}{~\shortstack{$<$ \\[-0.07cm]
      $\sim$}}~}
\makeatother

\title{Extraction of anomalous Higgs interactions at a muon collider: the advantages of $Z$-fusion}

\author[a]{Jayita Lahiri,}
\author[a]{Athul P,}
\author[a,b]{Biswarup Mukhopadhyaya,}
\author[a]{Ritesh K. Singh}

\affiliation[a]{Department of Physical Sciences, Indian Institute of Science Education and Research Kolkata, Mohanpur - 741246, India,}

\affiliation[b]{School of Physical Sciences, Indian Association for the Cultivation of Science, 2A \protect\& 2B Raja S. C. Mallick Road, Jadavpur, Kolkata - 700032, India.}

\emailAdd{jayitalahiri@iiserkol.ac.in}
\emailAdd{ap22rs013@iiserkol.ac.in}
\emailAdd{biswarup.mukho@gmail.com}
\emailAdd{ritesh.singh@iiserkol.ac.in}

\abstract{We explore the potential of a muon collider in  extracting the trilinear self-coupling strength 
of the Higgs boson ($h$), which has a crucial role in finding out if it exhibits any departure from the phenomenology
set down by the standard model (SM). We point out that $Z$-fusion at a muon collider can give us rather clean 
and statistically significant signals of the Higgs self-coupling  via the channel $ \mu^+ \mu^- \rightarrow \mu^+ \mu^- hh $,
with appropriate event selection criteria, which owe themselves to the choice of $Z$-fusion as against $W$-fusion processes.
We also show that, in the way of deciding whether it is the SM Higgs, not only has  the multiplicative modification
$\kappa_\lambda$ to the trilinear Higgs self-coupling a role, but also the modifiers $\kappa_V$ and $\kappa_{2V}$
for the interactions $hVV$ and $hhVV$ ($V=$ weak gauge bosons) which contribute crucially, through  total rates
as well as kinematical distributions. A cut-based analysis for $\sqrt s = 10$ TeV and $\int{\cal{L}} dt = 10~ab^{-1}$ 
thus reveals that the extraction of a singly varying $\kappa_\lambda$ is possible within $0.92 < \kappa_\lambda < 1.09$ ($0.85 < \kappa_\lambda < 1.19$) at 68\%(95\%) C.L. level, which highlights the merit of the $Z$-fusion approach, as compared to the erstwhile analyses based mostly on $W$-fusion. 

We have also shown the confidence level contours with more than one coupling modifier at a time, which demonstrate the explorability of $\kappa_V$ and $\kappa_{2V}$ via similar analyses.
  }

\begin{document}

\maketitle

\section{Introduction}

Ever since the discovery of the $\approx$ 125-GeV neutral scalar particle ($h$) at the Large Hadron Collider (LHC), there has been little doubt that it has a pivotal role in electroweak symmetry breaking. However,
the question as to whether it is `the Higgs boson' of the standard Glashow-Salam-Weinberg (GSW) model
or `a Higgs-like boson' is still not answered conclusively. A crucial measurement that could settle the issue 
is that of
the precise value of the self-interaction strength of  $h$ (henceforth referred to simply as `Higgs').

The standard model (SM) Higgs Potential is
\begin{equation}
V =  \frac{1}{2} m_h^2 h^2 + \lambda_{SM} vh^3 + \frac{1}{4} \lambda_{SM} h^4
\end{equation}

\noindent
where $\lambda_{SM} = m_h^2/(2v^2)$, $v$ being the Higgs vacuum expectation value (vev), whose
magnitude is given by the $W$-boson mass. Following experimental results,
$m_h\approx$125 GeV implies $\lambda_{SM} \approx$ 0.129. Therefore, a precise measurement of
$\lambda_{SM}$ in processes like $pp \rightarrow h^{(*)} \rightarrow hh$ should {\it in principle}
tell us whether h is the SM Higgs boson~\cite{Glover:1987nx,Dicus:1987ic,Plehn:1996wb,Djouadi:1999rca,Dawson:1998py,Baur:2002qd,Binoth:2006ym,Baur:2003gpa,Baglio:2012np,Grigo:2013rya,Barger:2013jfa,Adhikary:2017jtu,Adhikary:2020fqf}. 

{\it In practice}, however, the above scheme is beset with difficulties at the LHC. The main reasons behind this
are that (a) the signals are small compared to backgrounds, (b) the amplitudes driven by $\lambda_{SM}$ 
interfere (destructively) with, for example, those arising from top-mediated contributions, and
(c) large uncertainties accrue from QCD corrections.  Consequently, the 95\% limits on 
$\kappa_\lambda = \lambda/\lambda_{SM}$ with an integrated luminosity of $140 fb^{-1}$, are reported by
the two LHC collaborations to be $-1.5 \lsim \kappa_\lambda \lsim 6.5$ ~\cite{ATLAS:2026zrn,ATLAS:2026pdi} by ATLAS, $-1.4 \lsim \kappa_\lambda \lsim 7.8$~\cite{CMS:2024awa} by CMS and
 $-0.71<\kappa_\lambda<6.1$ \cite{CMS:2026nuu} by combined ATLAS and CMS. In spite of  prospects for further improvement
 at the high-luminosity run, the task remains quite challenging as a whole. The projected limits from the HL-LHC run is $0.74 \lsim \kappa_\lambda  \lsim 1.29$~\cite{ATLAS:2025eii} at 68\% C.L., assuming SM-like scenario.
 
 \begin{table}[htbp]
    \centering
    \begin{tabular}{|c|c|c|}
        \hline
          Limits  & Lum ($fb^{-1}$) &  \\
        \hline
        $[-1.5, 6.5]$ at 95\%CL & 140 & ATLAS \\
        \hline
        $[-1.4, 7.8]$ at 95\%CL & 140 & CMS \\
        \hline
         $[-0.71, 6.1]$ at 95\% CL  & 140 & ATLAS + CMS \\
        \hline
        [0.74, 1.29] at 68\% CL & 3000 & HL-LHC \\
        \hline        
    \end{tabular}
    \caption{The current and the projected limits on $\kappa_\lambda$ at the LHC}
    \label{Existing_limtstable}
\end{table}

 It is natural to think of leptonic collisions as channels for di-Higgs production. Although the potential of
 $e^{+} e^{-}$ colliders has been investigated, one feels compelled to go beyond them, especially when
 the basic question is of such fundamental importance. It is in this spirit that we investigate here di-Higgs 
 production at a high-energy $\mu^{+} \mu^{-}$ collider~\cite{InternationalMuonCollider:2025sys,InternationalMuonCollider:2024jyv,Accettura:2023ked,Black:2022cth,Han:2022ubw,Palmer:1996gs,Ankenbrandt:1999cta,Delahaye:2019omf,AlAli:2021let,Schulte:2021eyr}, but with a somewhat different emphasis, as compared
 with other extant studies~\cite{Andreetto:2024rra,Zuliani:2025dnd,Andreetto:2026jxm}.
 
 The features of an envisioned muon collider, which can best serve a study of Higgs self-interaction,
 are :
 
 \begin{itemize}
 \item The practicability of achieving centre-of-mass energies up to 10 TeV or more, which reduces
 the backgrounds to di-Higgs signals.
 
 \item Integrated luminosities ranging up to $\approx$ 10 $ab^{-1}$, assuming an estimated energy
 consumption of 1 Terawatt-hour/year. Improvement on this may push the luminosity frontier further ahead. 
 
 \item The reduction of backgrounds induced by strong interactions, especially when one can tag muons
 in the final state, thereby enabling the implementation of cuts  that are prototypical of
 vector boson fusion (VBF) processes.
 
 \item The `in-principle'
 possibility of identifying extremely  forward muons ($|\eta| \rightarrow 6-7$), as suggested in the context of
 the MUSIC detector~\cite{Andreetto:2025mrd,Andreetto:2026gvm}.

 \end{itemize}

It is largely agreed that the VBF provides the most useful modes of new physics search at a muon collider~\cite{Andreetto:2026pyu}. This applies
to di-Higgs production, too, as has been studied in some recent works. However, such studies mostly emphasize
the dominant role of $W$-fusion, and analyze final states driven by both the $W$-and $Z$-bosons. 

We point out here that {\it the analysis becomes cleaner and more transparent, if one considers  exclusively the production of di-Higgs final states through $Z$-fusion.} This leads to $\mu^+ \mu^- \rightarrow \mu^+ \mu^- hh$ with the
di-Higgs decay products lying in the rapidity gap between the two energetic, oppositely moving forward muons
which can be tagged rather cleanly. This brings in all beneficial features of VBF at the LHC minus the uncertainties
of QCD-effects. The usual event-selection criteria pertaining to VBF are also applicable with minor modifications.
The reduction in event rates as compared to W-fusion processes gets compensated, partially by the clear distinction provided by two forward muon jets, and partially through the large luminosity compared to the LHC where $Z$-fusion can lead to rather small signal significance. In addition, $Z$-fusion products  have less 
 beam-induced background (BIB) at a muon collider, since the in-flight decay  of some muons may fake the di-neutrino final states resulting from $W$-fusion.
 
 There is one more issue  whereby $Z$-fusion,  considered in isolation,
 can enhance the precision of di-Higgs studies. As we shall see in detail in the subsequent sections, the amplitude for $hh$-production involves not only the self-coupling $\lambda$, but also the $hVV$ and $hhVV$ interaction strengths (where $V =W, Z$). Therefore, in a realistic investigation, one has to take into account likely effects of the corresponding 
 multiplicative modifications of SM values, parameterized by  $\kappa_V$ and $\kappa_{2V}$, in addition to the already introduced parameter $\kappa_\lambda$. It is in particular
 worthwhile to see not only how much their deviation from unity
affects the total di-Higgs rates but also whether they can affect kinematical distributions of the final states,
within the limits on their values independently obtained from the LHC data. This also lends additional insight
into the relative roles of the various anomalous couplings in settling the `the-Higgs vs a-Higgs' issue.
The extraction of such information from VBF at a muon collider is naturally facilitated if one can restrict the
contamination by non-VBF amplitudes to a minimum.  It is thus important to use those final states which
are clearly distinguishable with the help of `VBF cuts'. This re-affirms the efficacy of $Z$-fusion events,
where the large luminosity of a muon collider helps.

The special usefulness of our approach lies in the following points:

\begin{enumerate}
\item Event tagging and kinematical separation between signal and background are handled more efficiently by $Z$-fusion.
\item Beam-induced backgrounds can be minimized as much as possible. 
\item Consequently, the contamination of the signal by background is minimized and signals can be clearly separated, which enables precision measurement of $\lambda_{SM}$. Furthermore, the extraction of anomalous couplings from the signals is demonstrated to be more precise than is hitherto envisioned, through the use of appropriate kinematic variables.
\item The large luminosity of a multi-TeV muon collider is amply utilized. This underscores the importance of effective interception of very forward muons.
\item The interplay among different types of anomalous Higgs couplings is important; its role has been given proper coverage.
\end{enumerate}

In section \ref{zfusion}, we reiterate the advantages of $Z$-fusion at muon colliders. Section \ref{klkvk2v} contains a summary
of the relative roles of the three aforesaid anomalous couplings in the context of our study. Section~\ref{mumerical_analysis} reports the signals, backgrounds, and  numerical results, based on a cut-based analysis.
We conclude in Section \ref{conclusion}.

\section{Why $Z$-fusion?}
\label{zfusion}
Although the advantages of  studying $Z$-fusion events for our purpose have been adumbrated in the
introduction, this class of processes is of  general interest,  keeping the very conception of muon
colliders in mind. We therefore summarise them separately below.

\begin{enumerate}
\item For any non-strongly interacting particle $X$, particularly when it interacts with  weak gauge bosons
either at the tree-level or via effective interactions, $Z$-fusion can lead to
$\mu^+\mu^- \rightarrow \mu^+\mu^- XX$~\footnote{In principle, single $X$ production is also possible.}, 
generating two energetic, high-rapidity muons in opposite directions. The resultant 3-momentum of the $X$-pair
points in a direction within the  rapidity gap between the final-state muon pair. This is true whether $X$ is an 
SM particle or arises out of new physics.
 Thus it is possible to use the forward muons to tag such events.

\item The SM backgrounds are rather easily suppressed with the help of cuts analogous to those applied at hadron colliders. The added advantage for colliding muons is that the transition is by default free of color exchange between the forward muons.
 Also, unlike in hadron collisions, the  signal does not have backgrounds such as those coming from both hard as well as soft pomeron exchange. 

\item For $W$-fusion, one has di-neutrino final states. The easily recognisable, forward dimuons with opposite-sign pseudorapidities are thus not available to tag and distinguish particles $X$ mentioned above. For $Z$-fusion,
in contrast, one is empowered by the VBF-cuts. {\it These not only establish the genuineness of the signal events but 
also suppress beam-induced backgrounds (BIB) where decaying muons result in  di-neutrinos faking $W$-fusion
products. }

\item $Z$-fusion processes lead to a large number of muons with very high rapidity. The number of such muons 
rises sharply with $|\eta_\mu|$. Thus the large integrated luminosity of a muon collider is put to best use if the region
corresponding to $|\eta_\mu|\lsim$5-7 can efficiently detect energetic muons. Preliminary studies \cite{Ruhdorfer:2023uea,Ruhdorfer:2024dgz} indicate
that it is indeed possible.

\item The $Z$-fusion event rates are about one order of magnitude smaller than those for $W$-fusion.  Still, the large integrated luminosity of the order of $10~ab^{-1}$ can compensate such a shortfall, and the high efficiencies of
the VBF cuts result in more effective separation between signal and backgrounds. In principle, the luminosity
can go further up, if it is possible to have  power consumption higher than a few $ab^{-1} TWh^{-1}$
for centre-of-mass energies $\gsim 10$~TeV. 

\end{enumerate}

\section{The decisive parameters: $\kappa_\lambda, \kappa_V, \kappa_{2V}$}
\label{klkvk2v}

It has already been emphasized that the $hVV$ and $hhVV$ vertices also influence di-Higgs production together with the tri-linear Higgs self-interaction. We parametrize the new physics effect in the $hVV$, $hhVV$ and $hhh$ vertices in terms of SM coupling modifiers $\kappa_V, \kappa_{2V}$ and $\kappa_{\lambda}$ respectively. The diagrams where these interactions participate in tree-level di-Higgs production at a muon collider via $Z$-fusion are shown below in Fig.~\ref{feyndiag_hh}. 

% \begin{figure}[!htbp]
\begin{figure}[H]
    \centering
       \includegraphics[width=\textwidth]{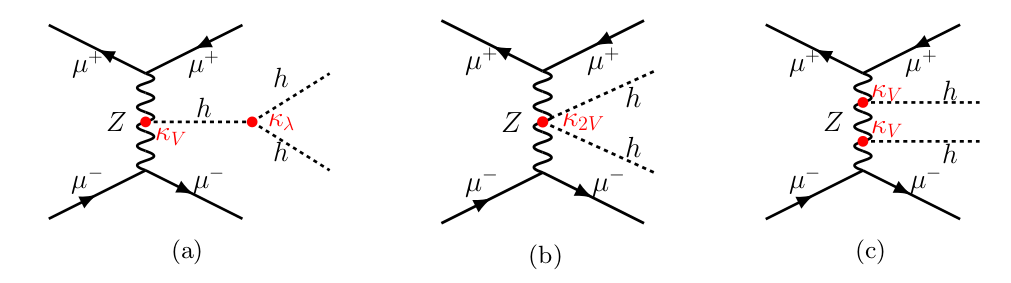}
  \caption{Feynman diagrams contributing to di-Higgs final state at a muon collider via $Z$-fusion.}
    \label{feyndiag_hh}
\end{figure}

The following observations emerge out of the diagrams shown in Fig.~\ref{feyndiag_hh}.

\begin{itemize}
% {\color{blue}}
\item In the SM limit, diagrams Fig.~\ref{feyndiag_hh}(b) and (c) contribute dominantly to di-Higgs production via $Z$-fusion. 
\item Destructive interference between Fig.~\ref{feyndiag_hh}(b) and (c) occurs maximally for $\kappa_{2V} = \kappa_V^2$. This equality can be violated if non-doublet scalars are present, which will differently affect the di-Higgs event rate and measurement of the effective self-coupling, than in the case where they are equal. This will appropriately percolate into the measurement of the effective self-coupling of Higgs. 
\item The current experimental measurement of $\kappa_V$ and $\kappa_{2V}$ puts stringent limits on both parameters:
 $0.94 < \kappa_V < 1.1$~\cite{CMS:2022dwd} and $0.73 < \kappa_{2V} < 1.30$~\cite{CMS:2026nuu} at 68\% C.L.
\item We take up a model-independent study, where $\kappa_V = 1 + \Delta \kappa_V$ and $\kappa_{2V} = 1 + \Delta \kappa_{2V}$.
\item As we will see soon, non-zero values of $\Delta\kappa_V$ and $\Delta\kappa_{2V}$ affect not only the total di-Higgs event rate but also kinematical distributions. However, the anomalous couplings should be small enough not to exceed their experimental limits. 
\item Di-Higgs production at muon collider has been considered in some earlier works~\cite{Han:2020pif,Cheung:2026vdk}. In \cite{Cheung:2026vdk}, $\kappa_V$, $\kappa_{2V}$ have been fixed at 1, and only the effect of varying $\kappa_{\lambda}$ has been reported. In \cite{Han:2020pif}, on the other hand, simultaneous variation of $\kappa_{\lambda}$ and $\kappa_{2V}$ has been studied while $\kappa_V$ has been fixed at 1, on the ground that its deviation from unity is negligible given the strong experimental constraints on $\kappa_V$. These works mostly dwell upon $W$-fusion. In notable contrast, our study focuses exclusively on $Z$-fusion processes, and analyses the comparative roles of $\kappa_\lambda, \kappa_V$ and $\kappa_{2V}$ in di-Higgs production. 
\item The total rate of di-Higgs production can be parametrized as follows:
\begin{equation}
\sigma_{hh} = a \kappa_V^4 + b \kappa_{2V}^2 + c \kappa_{V}^2 \kappa_{2V} + d\kappa_V^2 \kappa_{\lambda}^2   + e \kappa_{V}^3 \kappa_{\lambda} + f\kappa_{\lambda} \kappa_{V} \kappa_{2V}
\label{parametric}
\end{equation}   
From Eq.~(\ref{parametric}), it is clear that the event rate is driven by $\kappa_V^4$. Therefore, a small change in $\kappa_V$ can in principle impact the di-Higgs production rate appreciably. Therefore, including the variation of $\kappa_V$ along with $\kappa_{\lambda}$ and $\kappa_{2V}$, in our study makes it exhaustive.
\item $Z$-fusion separates VBF events from backgrounds more effectively. This leads to clearer estimates of the variations of differential signal cross-sections with $\kappa_V$ and $\kappa_{2V}$ even within the stringent limits on these anomalous couplings coming from experiments. This alters the limits on them which emerge from the muon collision data.
\end{itemize}

\section{Signal, backgrounds and precision: results of a cut-based analysis}

\label{mumerical_analysis}
\subsection{Signal, background and cuts}

We present our results in the context of a $\mu^+\mu^-$ collider running with $\sqrt{s}=10$~TeV and an integrated luminosity of 10~$ab^{-1}$. The Higgs bosons pair-produced via $Z$-fusion are analyzed in the final state, where both of them decay into a $b\bar b$ pair. We insist on three out of the four $b$-jets being tagged. Further, the four jets are studied in various pairs, only those pairs are selected as two reconstructed Higgs candidates, whose invariant masses are the closest to each other and to the Higgs boson mass. Some reasons for choosing such a final state are (a) the sheer event rate, and (b) the possibility of fully reconstructing the Higgs pair, albeit approximately. We generate our parton-level events in {\tt Madgraph-3.5.5}~\cite{Alwall:2014hca,Alwall:2011uj}. We have applied the following generation-level cuts to start with:

\begin{itemize}
    \item Cut 1: $p_T$ of the muons $> 10$ GeV,
    \item Cut 2: $\Delta R$ between two muons $>0.4$,
    \item Cut 3: $p_T$ of b $>20$ GeV,
    \item Cut 4: $\Delta R$ between two $b$'s $>0.2$,
    \item Cut 5: $\Delta R$ between $b$ and muon $>0.2$,
    \item Cut 6: Invariant mass of $b\bar b$ pair $>5$ GeV.
\end{itemize}

\noindent
The showering and hadronization are done with {\tt Pythia8}~\cite{Sjostrand:2007gs,Sjostrand:2014zea,Bierlich:2022pfr}. Finally, {\tt Delphes-3.5}~\cite{Selvaggi:2014mya} has been used for the detector simulation, where the muon collider card has been made use of. 

SM background channels are {\it prima facie} numerous. However, the $Z$ fusion channel allows us to use the VBF cuts closely analogous to those used at the LHC, after which most of the backgrounds get suppressed, especially by virtue of s-channel suppression. These cuts are listed below. 

\begin{itemize}
\item Cut 7: $2 < |\eta_{\mu}| < 7$,
\item Cut 8: Invariant mass of the muon pair $> 1$ TeV,
\item Cut 9: Products of the pseudorapidities of the two forward muons $<0$,
\item Cut 10: The rapidity of 4$b$ system should be in the rapidity gap between the forward muons. 
\end{itemize}

\begin{figure}[!htbp]
\centering
\includegraphics[width=13cm,height=7.5cm]{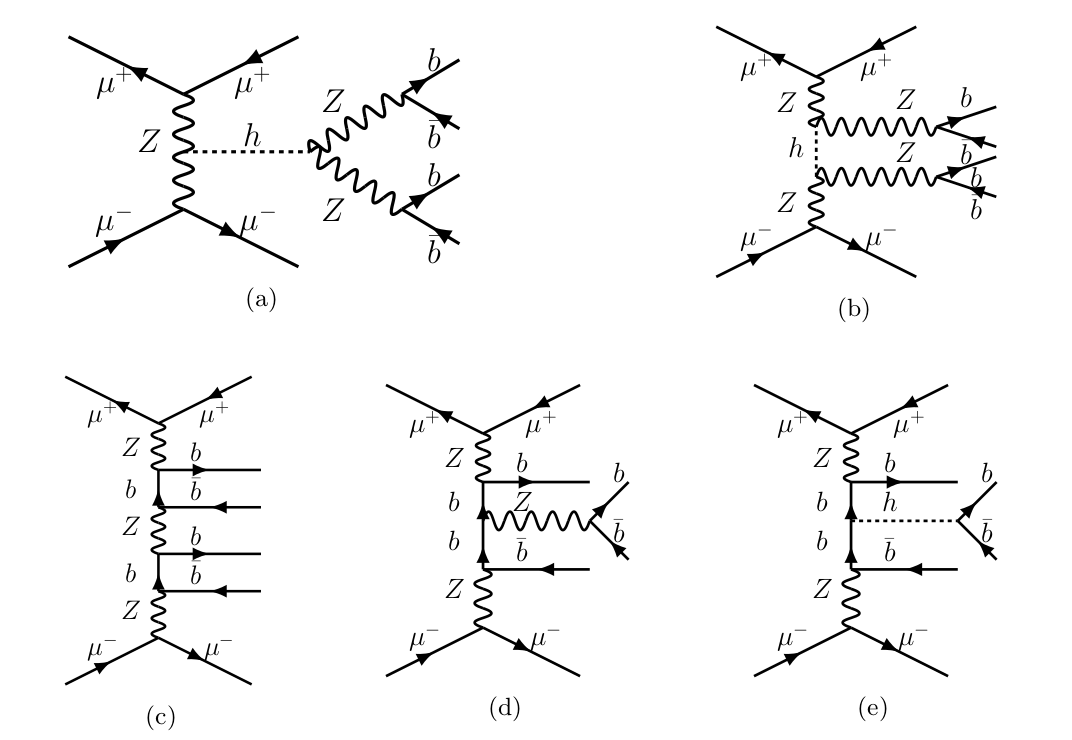}
 \caption{Representative Feynman diagrams leading to irreducible contribution to $4b$ final state after applying VBF cuts, at a muon collider in $Z$-fusion.}
\label{feyndiag_bkg}
\end{figure}

Nevertheless, some irreducible backgrounds still remain, such as 
$Z$-pair production via VBF, which becomes a problem because $b$-pairs from $Z$ can percolate into the Higgs decay data after showering, hadronization, and detector effects. In addition, there can be non-resonant 4$b$ production also. We present a few representative diagrams of such irreducible category in Fig.~\ref{feyndiag_bkg}. We have found that a parton-level calculation restricts these irreducible backgrounds to be within $3-4\%$ of the signal. However, they can be larger ($\lsim 40\%$), once showering, hadronization, and detector effects are included. One major reason for worsening of background rejection is the poor mass resolution for the reconstructed Higgs in the $b\bar b$ final state, once the showering, hadronization, and detector effects are taken into account. Therefore, in a cut-and-count analysis, the effects of the irreducible non-di-Higgs contribution remain unavoidable.

\subsection{Results for variation with $\kappa_{\lambda}$ with fixed $\kappa_V$ and $\kappa_{2V}$}

\subsubsection{Total rates}

Denoting the cross section for $\mu^+\mu^- \to \mu^+\mu^-2b2\bar{b}$ by $\sigma_{full}$ and the di-Higgs mediated rate by $\sigma_{hh}$, we note that the signal purity $P=\frac{\sigma_{hh}}{\sigma_{full}}=0.71 $ for SM couplings with the VBF cuts discussed above. Comparing {\em no di-Higgs hypothesis} against the full SM contribution (including di-Higgs) leads to a $17\sigma$ significance~\footnote{ For ${\cal L}_{int}=3~ab^{-1}$, the significance $\approx 9\sigma$}for the discovery of di-Higgs process at an integrated luminosity of $10$ ab$^{-1}$.

\begin{figure}[htbp]
    \centering

    \begin{subfigure}{0.32\textwidth}
        \centering
        \hspace*{-1.2cm}
        \includegraphics[width=\linewidth,height=4cm]{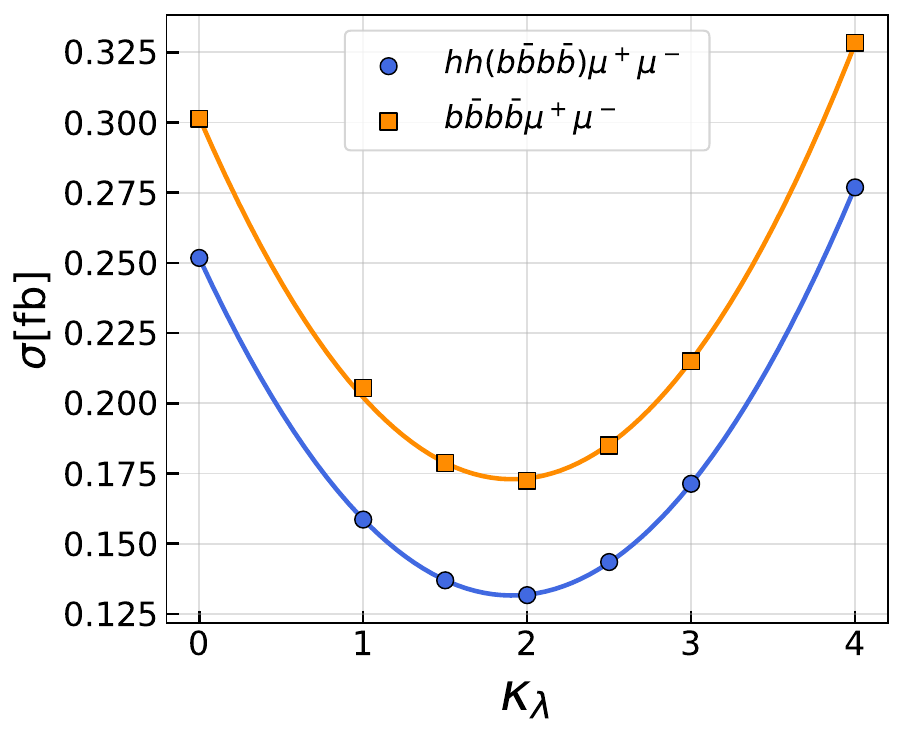}
        \caption{}
    \end{subfigure}
    \hfill
    \begin{subfigure}{0.65\textwidth}
        \centering
        \includegraphics[width=\linewidth,height=4cm]{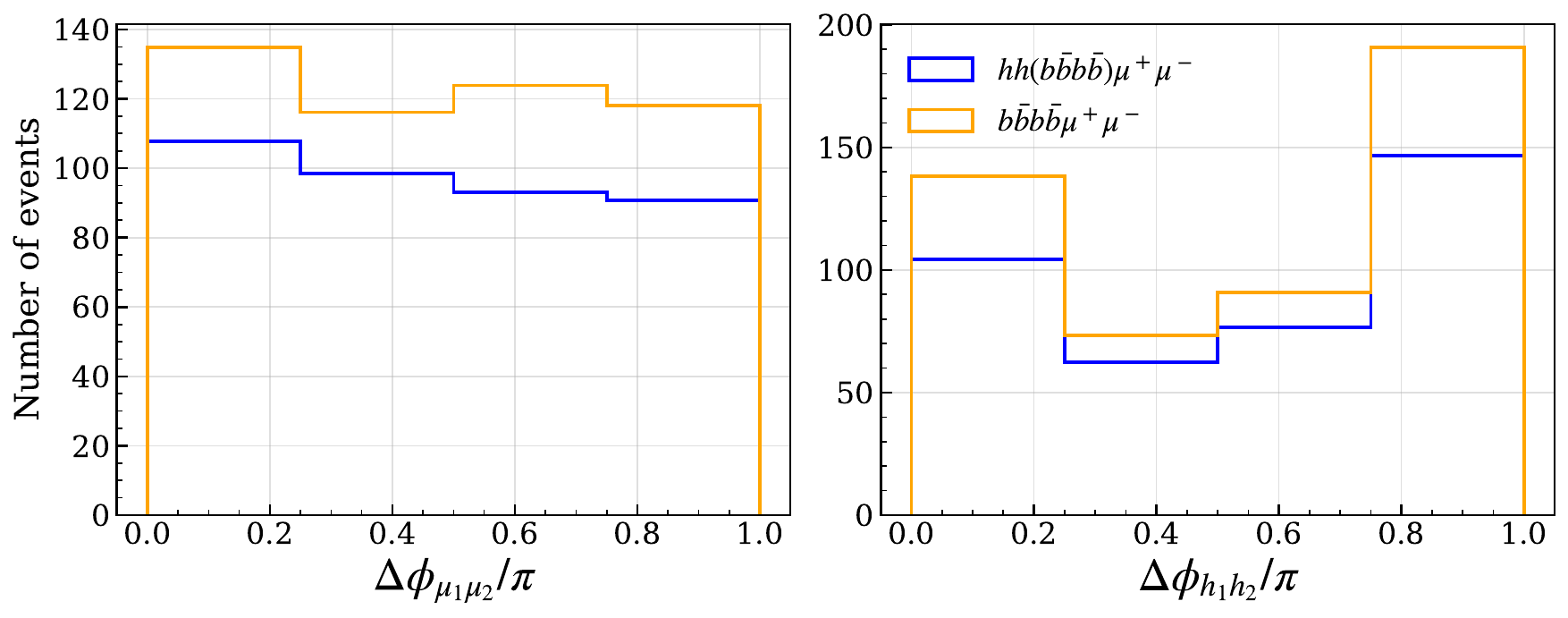}
        \caption{}
    \end{subfigure}
    \caption{(a) The production cross-section for the di-Higgs process,{\it~i.e.} $\mu^+\mu^- \rightarrow \mu^+\mu^- h (b\bar b) h(b \bar b)$ (blue) and the full process, {\it i.e.} $\mu^+\mu^- \rightarrow \mu^+\mu^- b\bar b b\bar b$ (orange) at $\sqrt{s}=10$ TeV after applying the generation-level cuts and some VBF cuts (Cut 1 - Cut 8). (b) $\Delta \phi/\pi$ distribution between the forward muon pair and the reconstructed Higgs pair respectively, for the di-Higgs process (blue) and the full process (orange). These distributions are obtained after applying all generation-level and VBF cuts (Cut 1 - Cut 10) as well as Delphes detector simulation. The y-axes in (b) and (c) represent the number of events at $\sqrt{s}=10$ TeV and ${\cal L}_{int}=10~ab^{-1}$. }
    \label{S_and_B}
\end{figure}

In Fig.\ref{S_and_B} we show the cross sections and the distributions for the full process and the only the di-Higgs contribution, demonstrating the high signal purity over the phase space. Further, Fig.\ref{S_and_B}(left) shows the variations of the two rates as a function of $\kappa_\lambda$ over the allowed range~\cite{CMS:2026nuu}, keeping the other two at the SM values. We note that the difference between  $\sigma_{full}$ and  $\sigma_{hh}$ is roughly constant over the range of $\kappa_\lambda$ shown. Thus it is sufficient to simulate the di-Higgs channel only for the studies, as one expects the irreducible background's rates and distributions to remain constant as the $\kappa$ parameters are varied.

For the di-Higgs channel, it is worth noting that destructive interference among the diagrams leads to a minimum at $\kappa_\lambda\approx 2$. Moreover, a reflection symmetry around the minimum results in a degeneracy in the cross-section at $\kappa_\lambda \approx 1$ and $\kappa_\lambda \approx 2.75$. As we will see in the next subsection, such a degeneracy can in principle be lifted by studying the kinematical distributions.

\subsubsection{Kinematic distributions}

\begin{figure}
    \centering
    \hspace*{-1.2cm}
    \includegraphics[width=16cm,height=12.5cm]{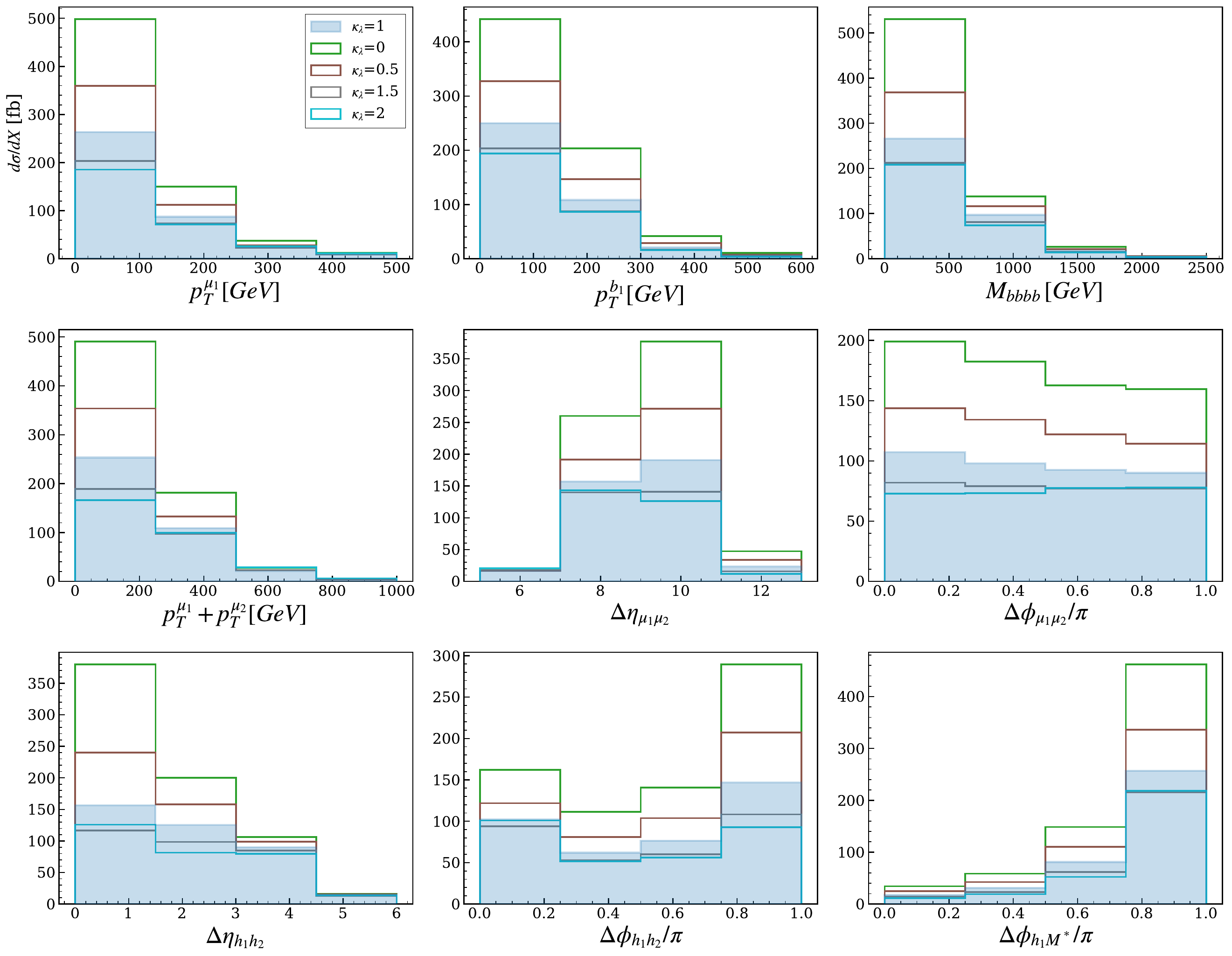}
    \caption{The expected bin-wise number of events as a function of various kinematical observables for $\mu^+\mu^- \rightarrow \mu^+\mu^- h (b\bar b) h (b \bar b)$ at $\sqrt{s}=10$ TeV and ${\cal L}_{int}=10~ab^{-1}$. In all the cases, $\kappa_V$ and $\kappa_{2V}$ are fixed at 1, only $\kappa_\lambda$ is varied. Here, $\mu_{1,2}$ and $h_{1,2}$ denote the $p_T$-ordered forward muons and reconstructed Higgs bosons, respectively, $b_1$ is the leading $b$-jet, and $M^*$ represents the reconstructed forward dimuon ($\mu^+\mu^-$) system. The $y$-axis label and color coding remain the same for all the plots.}
    \label{dist1}
\end{figure}

The degeneracy in the total cross-section corresponding to different $\kappa_\lambda$ values can be resolved by looking at the kinematical distributions. In this subsection we present various such distributions that help us distinguish between different $\kappa_\lambda$ values when $\kappa_V=\kappa_{2V}=1$ is assumed. Owing to the low efficiency of generating the full process contribution (of whom some representative diagrams are shown in Fig.~\ref{feyndiag_bkg}) with sufficient statistics, the irreducible non di-Higgs contribution has been estimated in the following way. For each observable, the differential background is estimated by,
\begin{equation}
    dB(SM)= d\sigma_{full}(SM)- d\sigma_{hh}(SM)
    % d\sigma_{full}(\kappa_\lambda) =  d\sigma_{hh}(\kappa_\lambda) + dB(SM)
\end{equation}
% $dB= d\sigma_{full}(SM)- d\sigma_{hh}(SM)$ 
Since the non di-Higgs contribution is nearly independent of variations in  $\kappa_\lambda$, apart from some small interference effects, it is reasonable  to approximate the full process contribution as,
\begin{equation}
    d\sigma_{full}(\kappa_\lambda) =  d\sigma_{hh}(\kappa_\lambda) + dB(SM)
\end{equation}

This approach has been adopted in studying all the distributions presented and the total rates. It is sufficient to study the $\kappa_\lambda$ variations of $\sigma_{hh}$ as a close approximation for the variations in the full process.

In Fig.~\ref{dist1}, we show the distributions of several kinematical variables for the di-Higgs process with $\kappa_\lambda$ variations. For the  analysis of the full process in the next section, bin-wise $dB(SM)$ additions will be made. Fig.~\ref{dist1} clearly shows the potential of these kinematic distributions to probe $\kappa_\lambda$ dependence. For example, the slope of the $|\Delta\Phi|/\pi$ distribution flips the sign when $\kappa_\lambda$ is varied from the SM value towards $\kappa_\lambda = 2$. The similar change in shape is also reflected in all the distributions shown in Fig.~\ref{dist1}. We reiterate that the degeneracy in the total rate between various $\kappa_\lambda$ values is lifted by these distributions.

\subsubsection{Chi-Squared Analysis}

To obtain the limits on $\kappa_\lambda$, a binned $\chi^2$ analysis is performed. We simulate events for a set of chosen values of $\kappa_\lambda$ keeping, $\kappa_V=\kappa_{2V}=1$. Making  this choice in Eq.~(\ref{parametric}), we get a quadratic dependence on $\kappa_\lambda$ as $\sigma_{hh} = d\kappa_{\lambda}^2   + (e+f)\kappa_{\lambda} + (a+b+c)$ for the total rates as well as for the bins. Unlike in Fig.~\ref{dist1}, we divide each of the observables into 4 quantile-based bins with respect to the SM values. In order to accommodate the background
contribution($dB$), a full process's simulated sample at SM is used. The differential background contribution is added to the di-Higgs process bin-wise for each observable. Out of the $36( =9\times4)$ bins, we used 22 independent bins which are sufficient for our analysis. These observables are fitted. The accuracy of the fit is assessed by comparing the fitted cross sections with the corresponding simulated predictions. This parametrization allows the cross section to be evaluated at arbitrary points in the parameter space without requiring additional event generation for every parameter configuration. Then we compute the $\chi^2$ as,
\begin{equation}
    \chi^2( \kappa_\lambda) = \Delta \mathbf{N}^T V^{-1} \Delta \mathbf{N}
    \label{chi2}
\end{equation}
where $\Delta N_\alpha \equiv N_\alpha(\kappa_\lambda) - N_\alpha(\kappa_\lambda = 1)$, with the index $\alpha \in \{1, \dots, N_{\text{bins}}\}$ running over all bins. $V$ represents the covariance matrix, estimated using an ensemble of pseudo-experiments generated around the SM expectation of the full process. For each pseudo-experiment, the expected event counts in the bins are fluctuated according to Poisson statistics. The resulting ensemble is used to determine the covariance between different bins.

\begin{figure}[!hptb]
    \centering
        \includegraphics[width=7.0cm,height=5.5cm]{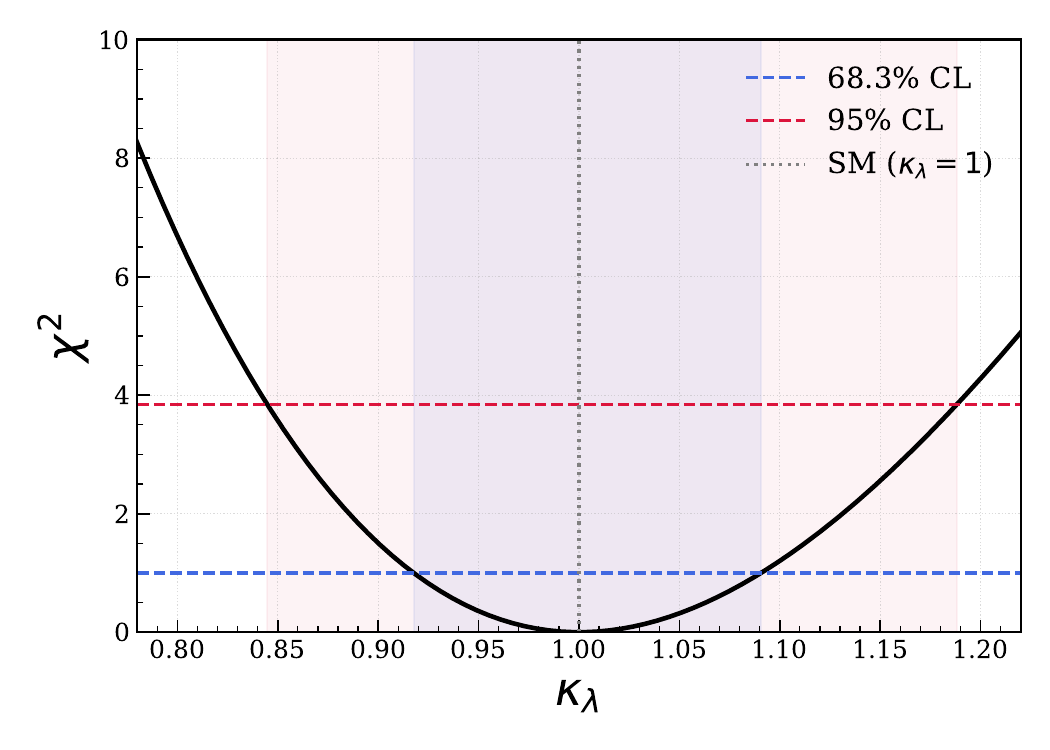}
        
    \caption{ $\chi^2$ as a function of $\kappa_\lambda$ at $\sqrt{s}=10\text{ TeV}$ and ${\cal L}_{int} = 10~ab^{-1}$, where the 68\% and 95\% C.L. intervals on $\kappa_\lambda$ (assuming no systematic uncertainties) are shown by the blue and red horizontal dashed lines, respectively.}
    \label{chisquare}
\end{figure}

In Fig.~\ref{chisquare} we present the $\chi^2(\kappa_\lambda)$ for the $\kappa_\lambda$ variations. At 68\% (95\%) C.L the blue (red) dashed horizontal line demonstrates the limits ie, $0.92 < \kappa_\lambda < 1.09$ ($0.85 < \kappa_\lambda < 1.19$).

%#####################################

\subsection{When $\kappa_V$ and $\kappa_{2V}$ also vary}

Next, we present the results for the variation of the total cross-section and differential distributions as a function of $\kappa_\lambda, \kappa_V$ and $\kappa_{2V}$ when they are allowed to vary simultaneously. The di-Higgs contribution depends on these three parameters, as stated before. The non di-Higgs processes contributing to the $\mu^+\mu^-b\bar b b \bar b$ final state may also be sensitive to $\kappa_V$ (see Fig.~\ref{feyndiag_bkg} for example). In this work, the role of deviation of $\kappa_V$ from 1 in the non-di-Higgs processes as well as their interferences is assumed to be sub-dominant and is therefore held constant ($\kappa_V = 1$) in the following discussion.  

\subsubsection{Total rates}

\begin{figure}[!hptb]
    \centering
    \hspace*{-0.6cm}
        \includegraphics[width=16.0cm,height=5.0cm]{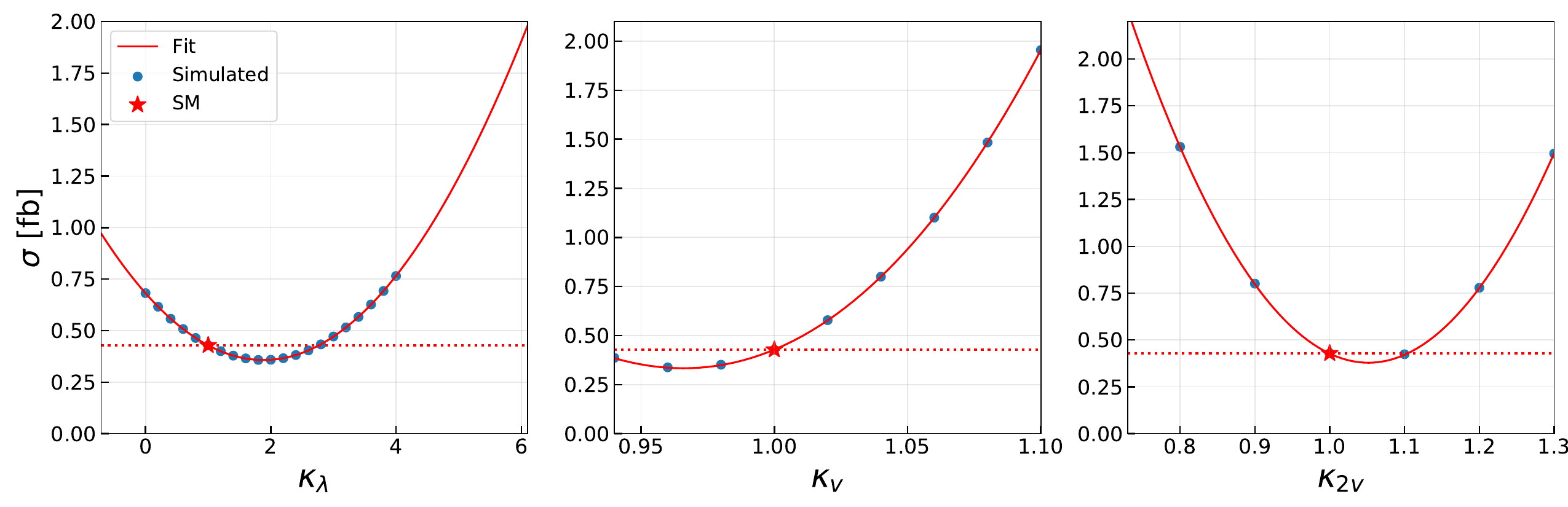}
    \caption{The production cross-section for the process $\mu^+\mu^- \rightarrow \mu^+\mu^- h h $ as a function of $\kappa_\lambda, \kappa_V$ and $\kappa_{2V}$. For each coupling modifier, the other two are kept at their SM values. In each case, the $x$-coordinates shown correspond to the experimentally allowed range for the concerned variable. }
    \label{sigmahh_klkvk2v}
\end{figure}

In Fig.~\ref{sigmahh_klkvk2v}, we show the $\mu^+\mu^- \rightarrow \mu^+ \mu^- h h$ cross-section as a function of $\kappa_\lambda, \kappa_V$ and $\kappa_{2V}$, while the ranges of each parameter are decided by their current experimental limits~\cite{CMS:2026nuu,CMS:2022dwd}. The cross-section numbers shown in the figure are after applying the generation-level basic cuts (Cut 1, Cut 2) and VBF cuts (Cut 7, Cut 8) on the forward muons. One can compare the allowed ranges for the three cases and see that the limit for $\kappa_V$ is the most restrictive while that of $\kappa_{2V}$ is slightly more relaxed. However, both are significantly more restrictive than the $\kappa_\lambda$ parameter. However, even with such strong restrictions, the variation of the di-Higgs cross-section is comparable among the three parameters. The reason behind the di-Higgs process being so sensitive to the variation of $\kappa_V$ even within a small experimentally allowed range is the $\kappa_V^4$ dependence of the total cross-section. The sensitivity of di-Higgs to $\kappa_{2V}$ is also significant, owing to its comparatively relaxed allowed range. 

One can also see the degeneracy in the total cross-section as a function of $\kappa_{2V}$, previously noted for the $\kappa_\lambda$ case. To remove that, we resort to various kinematical distributions as functions of $\kappa_V$ and $\kappa_{2V}$ and examine the simultaneously measurable ranges of all three parameters from the future di-Higgs data.

\subsubsection{Kinematic distributions}

\begin{figure}
\hspace*{-1.2cm}
    \centering
    \includegraphics[width=16cm,height=12.5cm]{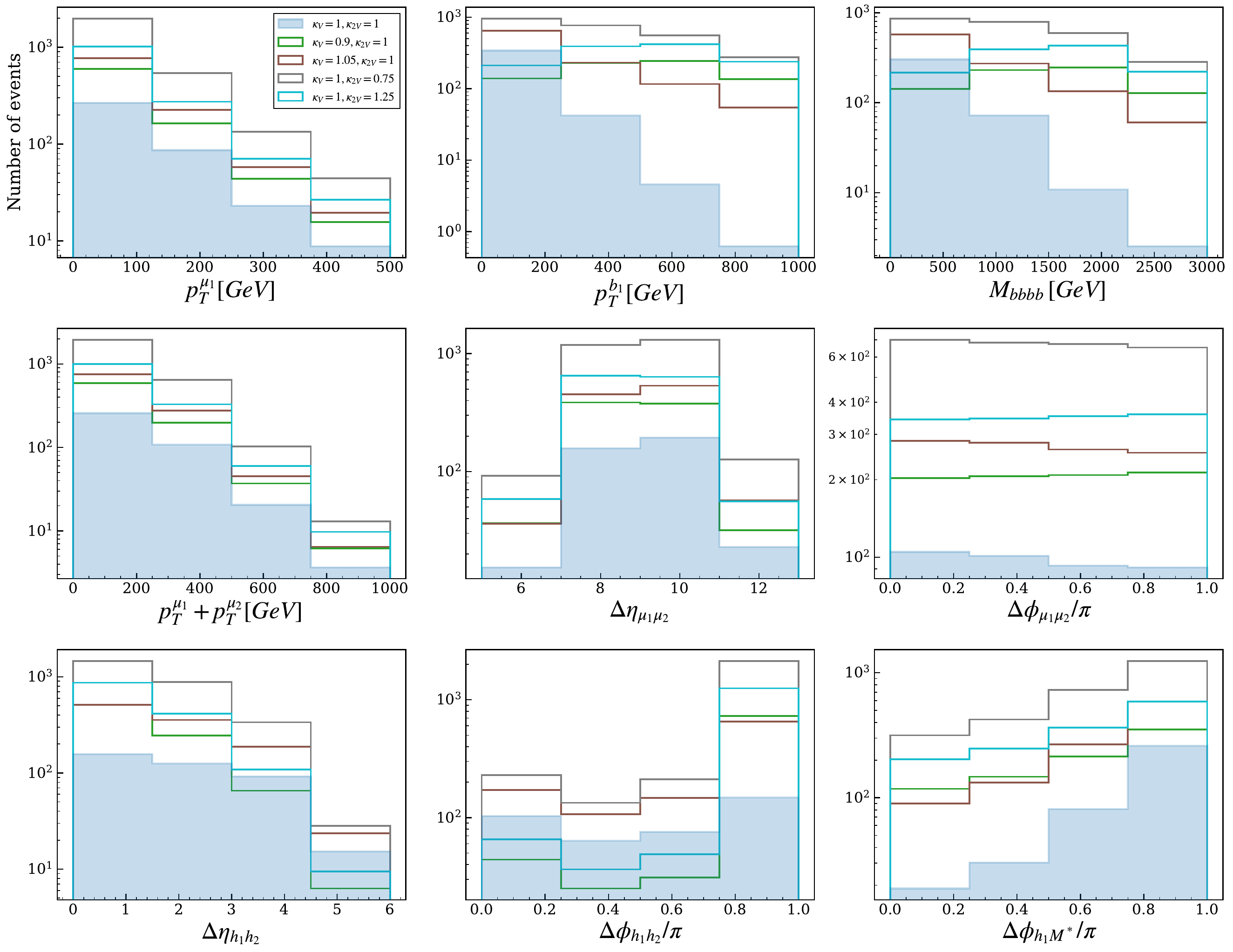}
    \caption{The expected bin-wise number of events as a function of various kinematical observables for $\mu^+\mu^- \rightarrow \mu^+\mu^- h (b\bar b) h (b \bar b)$ at $\sqrt{s} = 10$ TeV and ${\cal L}_{int}=10~ab^{-1}$. In all the cases $\kappa_\lambda$ is fixed at 1, while $k_V$ and $\kappa_{2V}$ are varied one at a time. As in Fig.~\ref{dist1}, $M^*$ denotes the reconstructed forward dimuon ($\mu^+\mu^-$) system. Axes labels and color coding remain same for all the plots. }
    \label{kinematics_kvk2v}
\end{figure}

Now we present various kinematical distributions which can potentially help us distinguish between the effects of different values of $\kappa_V$ and $\kappa_{2V}$. In Fig.~\ref{kinematics_kvk2v}, the green and brown colours show the change in $\kappa_V$ while $\kappa_{2V}$ and $\kappa_\lambda$ are fixed at 1. The grey and cyan colours on the other hand, show the variation in $\kappa_{2V}$ with $\kappa_{V}$ and $\kappa_\lambda$ held at 1. We also include the distributions in blue when all three parameters are at their SM values. All plots are made after applying Delphes simulation and all the generation-level and analysis cuts (Cut 1 to Cut 10). 

We can see the distributions for non-standard $\kappa_V, \kappa_{2V}$ show substantial deviation from their corresponding SM scenarios, while also maintaining substantial distinction between two non-standard values. Our study reveals the variables to which the differential distribution rates are relatively more sensitive are $p_T$ of the $b$-jets and the invariant mass of the 4$b$ system.

\subsubsection{Statistical Analysis}

\begin{figure}[!htbp]
    \hspace*{-0.9cm}
    \centering
       \includegraphics[width=15.5cm,height=5cm]{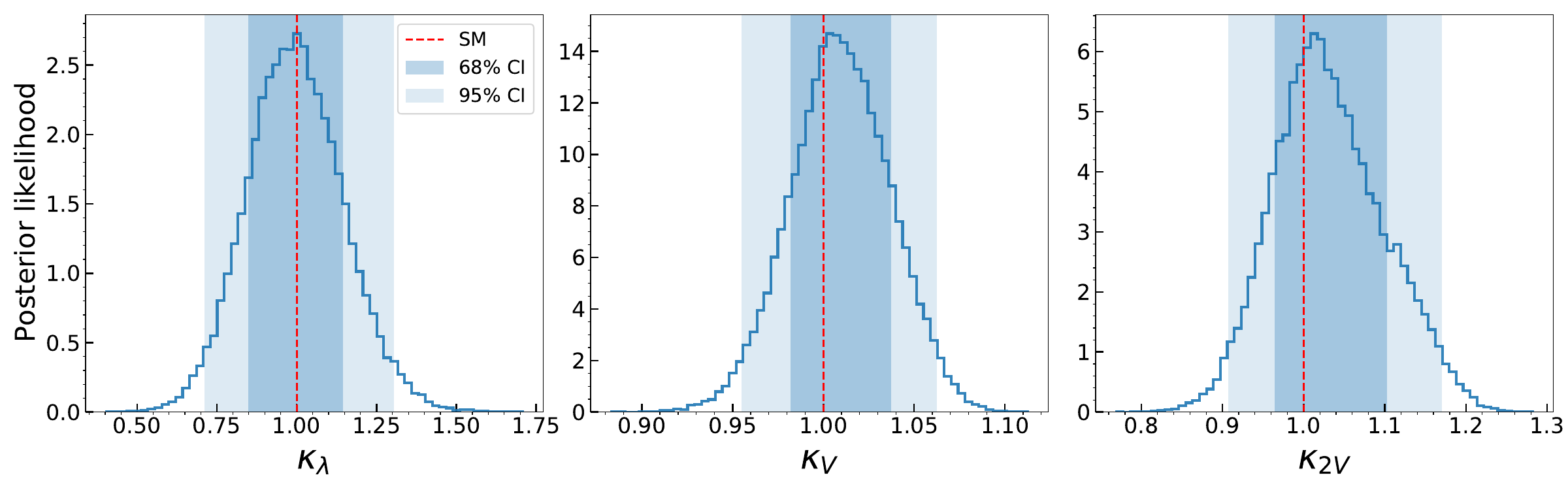}
    \hspace*{-0.95cm}
    \centering       
      \includegraphics[width=15.5cm,height=5cm]{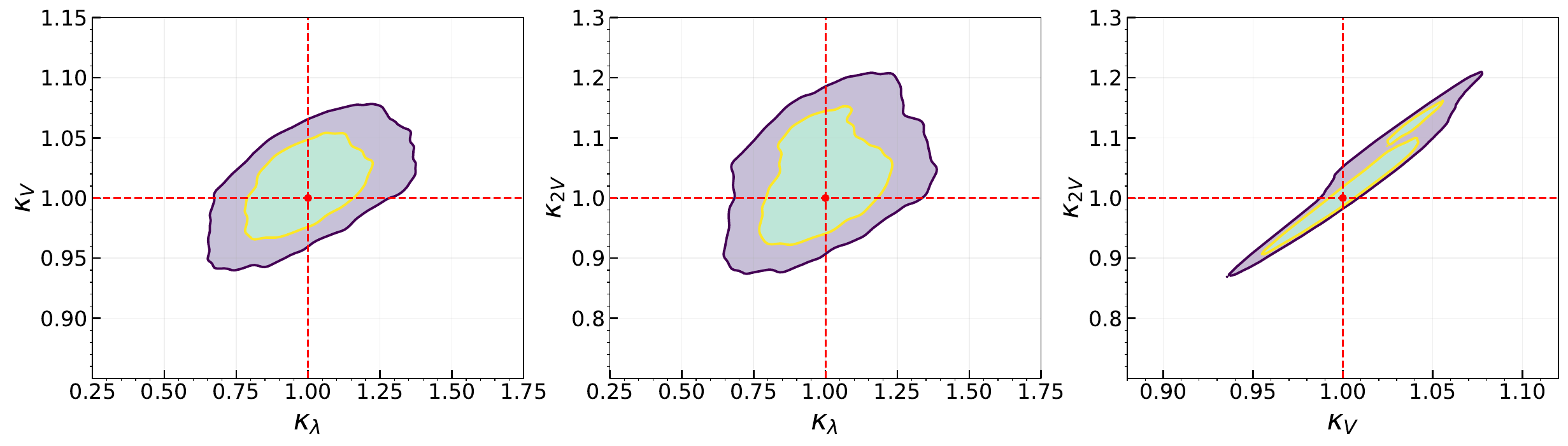}
   \caption{1D posterior likelihood for $\kappa_\lambda, \kappa_V$ and $\kappa_{2V}$ (top panel) and 2D pair-wise contours (68\% and 95\% C.L intervals) at $\sqrt{s}=10$ TeV and ${\cal L}_{int}=10~ab^{-1}$, while the third parameter is marginalised (bottom panel).}
    \label{2d_kvk2vkl}
\end{figure}

To investigate possible deviations from the Standard Model (SM), a binned statistical analysis is performed in the three-dimensional parameter space defined by the coupling modifiers $\kappa_\lambda$, $\kappa_V$, and $\kappa_{2V}$. Out of the 36 $( =9\times4)$ bins presented in Fig.~\ref{kinematics_kvk2v}, we used 25 independent ones and fitted using  Eq.~(\ref{parametric}). The $\chi^2$ is calculated using Eq.~(\ref{chi2}), where $N_{\alpha}(\kappa_\lambda)$ is changed to $N_{\alpha}(\kappa_\lambda,\kappa_V,\kappa_{2V})$. Then we performed an MCMC analysis. The likelihood of a given point in the parameter space is quantified using,
\begin{equation}
 \mathcal{L}(\kappa_\lambda ,\kappa_V, \kappa_{2V}) \propto \exp\left(-\frac{\chi^2(\kappa_\lambda ,\kappa_V, \kappa_{2V})}{2}\right)   
\end{equation}
The results of the MCMC analysis are shown in Fig.~\ref{2d_kvk2vkl}. The 1D posterior likelihood for $\kappa_\lambda$, $\kappa_V$, and $\kappa_{2V}$ are presented in the top panel, and the corresponding limits obtained are listed in Table \ref{klkvk2v_limtstable}. One can see that the limits on $\kappa_\lambda$ worsen compared to the single-parameter analysis of the previous subsection. Additionally, we obtain 68\% and 95\% B.C.I. on $\kappa_V$ and $\kappa_{2V}$, which are more stringent than their existing limits. We also present the 68\% (cyan) and 95\% C.L (purple) 2D contours, while the third parameter has been marginalized.

\begin{table}[htbp]
    \centering
    \begin{tabular}{|c|c|c|}
        \hline
         & $68\%$ BCI  & $95\%$ BCI  \\
        \hline
        $\kappa_\lambda$ & [0.85, 1.145] & [0.71, 1.3] \\
        \hline
        $\kappa_V$ & [0.98, 1.04] & [0.95, 1.06] \\
        \hline
        $\kappa_{2V}$  & [0.96 1.1] & [0.91, 1.17] \\
        \hline
    \end{tabular}
    \caption{The $68\%$ and the $95\%$ BCI expected from MCMC }
    \label{klkvk2v_limtstable}
\end{table}

\section{Summary and conclusions}

We have carried out a detailed investigation of the capacity of a high-energy $\mu^+\mu^-$ collider for unveiling the trilinear self-coupling of the Higgs boson, via di-Higgs production at $\sqrt{s} = 10$ TeV and $\int {\cal L} dt = 10~ab^{-1}$. In particular, we have pointed out that $Z$-boson fusion arguably paves the cleanest path for this study, where the large integrated luminosity and the facility for muon detection at high rapidities compensate for the suppression of rates compared to $W$-fusion, where beam-induced backgrounds pose a problem.

The process $\mu^+\mu^- \rightarrow \mu^+\mu^- h h$ (with two ultra-forward muons) has been studied, where each $h$ decays into a pair of $b\bar b$. The SM backgrounds are rather effectively suppressed by the traditional VBF cuts that can be used in $Z$-fusion. The primary goal has been to probe the self-coupling modifier $\kappa_\lambda$, whose  departure from unity would indicate that it is `a Higgs' rather than `the Higgs'. However, attention has also been paid to the roles of $\kappa_V$ and $\kappa_{2V}$,  the modifiers of the $hVV$ and $hhVV$ couplings, which also affect the event rates. It is noticed that $\kappa_V$ and $\kappa_{2V}$, even within their restricted allowed ranges, may have a non-trivial impact on the total rates as well as kinematic distributions, both of which have been demonstrated numerically. 

Our analysis has found that $\kappa_\lambda$ can be extracted within $8\%$ accuracy at $68\%$ C.L. ($\sim15\%$ at $95\%$ C.L.) while keeping $\kappa_V=1=\kappa_{2V}$. Even when the effects of $\kappa_V$ and $\kappa_{2V}$ are included, the estimated precision clearly remains considerably above what HL-LHC can achieve. It is important to note that our cut-based analysis itself yields comparable precision in $\kappa_\lambda$-extraction to what has been suggested by ANN-based studies focused largely on $W$-fusion\cite{Cheung:2026vdk}, due to the availability of event selection criteria based on forward muons. In addition, we also obtained the limits on $\kappa_V$ and $\kappa_{2V}$, see Table\ref{klkvk2v_limtstable}, which are better than current CMS/ATLAS limits.

The role of systematics has not been included here. However, the fact that our predicted signal purity ($P$) has been about 71\%, indicates that systematics is unlikely to be a serious issue. On the other hand, the success of this scheme requires the attainment of good muon detection efficiencies at large rapidities.

\label{conclusion}

\bibliographystyle{JHEP}
\bibliography{ref}

\end{document}